\documentclass[11pt]{article}
\usepackage[a4paper,margin=25mm]{geometry}
\usepackage[T1]{fontenc}
\usepackage{lmodern,microtype,indentfirst}
\usepackage{mathtools,amssymb,amsthm}
\usepackage{enumitem,needspace,titlesec}
\usepackage{titling}
\usepackage{tikz}
\usepackage[hidelinks]{hyperref}
\usepackage{bookmark}
\setlist[enumerate]{leftmargin=2.2em,itemsep=0.3em,topsep=0.4em}
\allowdisplaybreaks[2]
\renewcommand{\thesection}{\Roman{section}}

\titleformat{\section}{\normalfont\large\bfseries}{\thesection.}{0.6em}{\MakeUppercase}
\titleformat{\subsection}{\normalfont\normalsize\bfseries}{\Alph{subsection}.}{0.5em}{}
\titleformat{\subsubsection}{\normalfont\normalsize\itshape}{\arabic{subsubsection})}{0.5em}{}
\newtheorem{theorem}{Theorem}
\newtheorem{lemma}[theorem]{Lemma}
\newtheorem{proposition}[theorem]{Proposition}
\newtheorem{corollary}[theorem]{Corollary}
\newtheorem*{representationlemma}{Representation lemma}
\newcommand{\replemma}{\hyperref[lem:representation]{representation lemma}}
\theoremstyle{definition}
\newtheorem{example}[theorem]{Example}
\theoremstyle{remark}
\newtheorem*{remark}{Remark}
\newcommand{\FF}{\mathbb F}
\newcommand{\RR}{\mathbb R}
\newcommand{\CC}{\mathbb C}
\newcommand{\ZZ}{\mathbb Z}
\newcommand{\cl}{\operatorname{cl}}

\newcommand{\one}{\mathbf1}
\newcommand{\Ical}{\mathcal I}
\newcommand{\FC}{F_{C_n}}
\newcommand{\bu}{\boldsymbol u}
\newcommand{\bh}{\mathbf{h}}
\newcommand{\br}{\mathbf{r}}
\newcommand{\bg}{\mathbf{g}}
\newcommand{\bnu}{\boldsymbol{\nu}}
\newcommand{\urank}{\mathbf{u}}
\pretitle{\centering\LARGE}
\posttitle{\par\vspace{0.45em}}
\preauthor{\centering\large}
\newcommand{\authoremail}[1]{\href{mailto:#1}{\nolinkurl{#1}}}
\postauthor{\par\vspace{3pt}%
  \normalsize Xidian University\par\vspace{2pt}%
  \small\authoremail{haopeng.ke@stu.xidian.edu.cn}\qquad
  \authoremail{qichen@xidian.edu.cn}\par}
\predate{}\postdate{}

\title{Shannon-Tightness of Markov Random Fields}
\author{Haopeng Ke \quad and \quad Qi Chen}
\date{}
\hypersetup{
  pdftitle={Shannon-Tightness of Markov Random Fields},
  pdfauthor={Haopeng Ke and Qi Chen}
}

\begin{document}
\maketitle

\begin{abstract}
For a finite undirected graph $G$, the global Markov equalities define
a face $F_G$ of the Shannon cone. We call $G$ \emph{Shannon-tight} if
every polymatroid in $F_G$ is almost entropic. We prove that $G$ is
Shannon-tight if and only if it excludes the diamond $K_4-e$ as a
generalized minor, where vertex elimination is allowed in addition to
the ordinary minor operations. Equivalently, each component is a tree
with at most three leaves, a cycle, or a triangle with disjoint paths
attached at distinct vertices. For any Shannon-tight graph $G$, every integer-valued
polymatroid in $F_G$ has a linear representation over a finite field.
The graphs for which every integer-valued polymatroid in $F_G$ is
entropic in bits are exactly those with neither $C_4$ nor $K_{1,4}$
as an ordinary minor. The same criterion holds for linear representability
of all such polymatroids over $\FF_2$, or equivalently over every field.
We construct three complete flags with prescribed dimensions of sums
over an arbitrary field.
\end{abstract}

\section{Introduction}
\label{sec:introduction}

For four or more random variables, the Shannon inequalities alone do
not characterize the closure of the entropy region~\cite{ZhangYeung1998}.
Additional conditional independence constraints can make all
non-Shannon-type information inequalities redundant. Which constraints
have this effect? We answer this question for the global Markov
property of an undirected graph. We also ask when every integer-valued
polymatroid satisfying these constraints is itself an entropy function
in bits.

A Markov random field (MRF) uses graph separation to describe conditional
independence. Such models arise in statistical physics, image processing,
and statistical inference~\cite{Lauritzen1996,WainwrightJordan2008}.
For a fixed graph, the global Markov property is equivalent to the
collection of entropy equalities imposed by graph separation.
Equivalently, every $I$-measure atom whose support induces a disconnected
subgraph has weight zero~\cite{YeungLeeYe2002,Yeung2008,YeungEtAl2019}.
For a Markov chain, all nonzero atoms have positive weights and are
supported on intervals~\cite{KawabataYeung1992}.

Let $G=(V,E)$ be a finite simple undirected graph with $n=|V|$.
For $U\subseteq V$, let $V_1,\ldots,V_{s(U)}$ be the vertex sets of the
connected components of $G\setminus U$. We call $U$ a \emph{cutset} if
$s(U)\geq 2$ and denote the family of cutsets by $\mathcal U_G$.
For a finite-valued random vector $\mathbf X=(X_v:v\in V)$, write
$X_A=(X_v:v\in A)$ for $A\subseteq V$. The vector $\mathbf X$ forms an
MRF represented by $G$ if, for each $U\in\mathcal U_G$, the vectors
$X_{V_1},\ldots,X_{V_{s(U)}}$ are mutually independent given $X_U$.
This is the \emph{global Markov property}. We impose no strict
positivity assumption on the joint distribution.

Write $\Gamma_n^*$ for the entropy region and $\Gamma_n$ for the
Shannon cone. The global Markov equalities define a face $F_G$ of
$\Gamma_n$. An entropy function belongs to $F_G$ precisely when its
random variables form an MRF represented by $G$. We call $G$
\emph{Shannon-tight} if
\begin{equation}
  F_G\subseteq\overline{\Gamma_n^*}.
  \label{eq:classification-question}
\end{equation}
Thus every polymatroid satisfying the global Markov equalities of a
Shannon-tight graph is almost entropic.

Let $D=K_4-e$ be the \emph{diamond}, obtained by deleting one edge
from the complete graph on four vertices~\cite{McDiarmidPrzykucki2019}.
The ordinary minor operations are vertex deletion, edge deletion, and
edge contraction, with loops removed and parallel edges merged
\cite[Section~1.7]{uc:Diestel2017}. A \emph{vertex elimination} joins
all pairs of nonadjacent neighbours of a vertex and then deletes that
vertex~\cite{GolovachEtAl2015}.

\begin{theorem}\label{thm:intro-diamond}
A graph $G$ is Shannon-tight if and only if no sequence of ordinary
minor operations and vertex eliminations transforms $G$ into $D$.
\end{theorem}

The diamond is therefore the unique generalized forbidden minor for
Shannon-tightness. The role of vertex elimination is already apparent
for trees. Every ordinary minor of a tree is a forest. Yet eliminating
the centre of the star $K_{1,4}$ gives $K_4$, and deleting any edge
of $K_4$ gives $D$. Thus even a tree on five vertices can fail to be
Shannon-tight.

\Needspace{5\baselineskip}
An MRF represented by a tree is called a \emph{Markov tree}
\cite{YeungEtAl2019}. For these models the criterion takes a
particularly simple form.

\begin{theorem}\label{lem:intro-trees}
A tree $T$ is Shannon-tight if and only if it has at most three
leaves. Equivalently, every vertex of $T$ has degree at most three,
and at most one vertex has degree three.
\end{theorem}

A graph is Shannon-tight precisely when each component is
Shannon-tight. A connected Shannon-tight graph containing a cycle is
either a cycle or a triangle with disjoint paths attached at distinct
triangle vertices. Each path meets the triangle at one endpoint.
Theorem~\ref{thm:classification} gives the complete classification and an
equivalent criterion in terms of ordinary minors.

For a Shannon-tight graph $G$, we show that every integer-valued
$\bh\in F_G$ has a linear representation over some finite field $\FF_q$.
Such a representation gives random variables with joint entropies
$(\log_2 q)\bh(A)$ for all $A\subseteq V$. When $q=2$ the factor is one.
The next theorem characterizes the graphs for which every integer-valued
polymatroid in $F_G$ is entropic in bits without rescaling.

\Needspace{12\baselineskip}
\begin{theorem}[Exact entropicity in bits]\label{thm:exact}
For a finite simple graph $G$, the following conditions are equivalent.
\begin{enumerate}[label=\textup{(\roman*)},ref=\textup{(\roman*)}]
  \item Every integer-valued $\bh\in F_G$ is linearly representable
        over every field.\label{exact:all}
  \item Every integer-valued $\bh\in F_G$ is linearly representable
        over $\FF_2$.\label{exact:binary}
  \item For every integer-valued $\bh\in F_G$, there is a finite-valued
        MRF $\mathbf X$ represented by $G$ such that
        $H(X_A)=\bh(A)$ in bits for every $A\subseteq V$.\label{exact:entropy}
  \item $G$ has neither $C_4$ nor $K_{1,4}$ as an ordinary minor.\label{exact:minors}
\end{enumerate}
\end{theorem}

Among Shannon-tight graphs, the additional restriction in
Theorem~\ref{thm:exact} excludes exactly those with a cycle component
of length at least four. The distinction already appears on $C_4$.
The rank function of the uniform matroid $U_{2,4}$ belongs to $F_{C_4}$
and is representable over $\FF_3$, yet no four random variables have
these ranks as their joint entropies in bits.

The obstruction to Shannon-tightness comes from the V\'amos matroid.
Grouping its elements in pairs gives a polymatroid that satisfies the
Markov equality of the diamond but violates the Zhang--Yeung inequality.
An extension that preserves integer values carries both this obstruction
and the one on $C_4$ from a minor to the original graph.

For a tree with three branches, we decompose the polymatroid at the root.
The summand in which the root has full rank is determined by three
chains of nested sets. We construct three complete flags with the
prescribed ranks of sums over any chosen field. A $\Delta$--$Y$
transformation reduces triangles with attached paths to this tree
construction. For cycles, only one coefficient in the $I$-measure
expansion can be negative. Geometric Dilworth truncation accounts for
this coefficient.

Section~\ref{sec:preliminaries} gives the preliminaries.
Section~\ref{sec:classification} proves the graph classification
using the representations constructed in Section~\ref{sec:proofs}.
Section~\ref{sec:exact} proves Theorem~\ref{thm:exact}.

\section{Preliminaries}
\label{sec:preliminaries}

\subsection{The entropy region and the polymatroidal region}
\label{sec:entropy}

Let $N_n=\{1,\ldots,n\}$. The \emph{entropy function} of a finite-valued
random vector $\mathbf X=(X_i:i\in N_n)$ is the set function
$\bh(A)=H(X_A)$ for $A\subseteq N_n$, with $\bh(\varnothing)=0$.
We take logarithms to base two. The vector $\mathbf X$ is said to
\emph{characterize} $\bh$. The set of all such functions is the
\emph{entropy region} $\Gamma_n^*$ in the space
$\mathcal H_n=\RR^{2^{N_n}}$. We identify $N_n$ with any ground set
$V$ of size $n$ by relabelling.

A set function is \emph{normalized} if it vanishes at the empty set.
Every entropy function is normalized and satisfies the Shannon
inequalities
\begin{align}
  \bh(A)&\geq 0, \label{eq:nonnegativity}\\
  \bh(A)&\leq \bh(B) \qquad\text{if } A\subseteq B,
    \label{eq:monotonicity}\\
  \bh(A)+\bh(B)&\geq \bh(A\cap B)+\bh(A\cup B)
    \label{eq:submodularity}
\end{align}
for $A,B\subseteq V$. A normalized function satisfying
\eqref{eq:nonnegativity}--\eqref{eq:submodularity} is the rank function
of a \emph{polymatroid} on $V$. We identify a polymatroid with its rank
function. The set of all polymatroids on $V$ is the
\emph{polymatroidal region}, or \emph{Shannon cone}, $\Gamma_n$.

The Euclidean closure $\overline{\Gamma_n^*}$ is a closed convex cone
\cite[Theorem~15.5]{Yeung2008}. Its elements are \emph{almost entropic},
and
\[
  \Gamma_n^*\subseteq\overline{\Gamma_n^*}\subseteq\Gamma_n.
\]
Restriction, relabelling, and direct sums on disjoint ground sets
preserve almost entropicity.

\subsection{Polyhedral cones and their faces}
\label{sec:cones}

A proper face of a polyhedral cone is its intersection with a supporting
hyperplane. We also regard the cone itself as a face. A one-dimensional
face is an \emph{extreme ray}. Each face of a pointed polyhedral cone is
generated by the extreme rays it contains. For a rational polyhedral
cone, these rays have integer-valued generators.

In the subspace of normalized functions, $\Gamma_n$ is a pointed,
full-dimensional rational polyhedral cone. Its facets are given by the
elemental inequalities~\cite[Sections~14.1 and~14.6]{Yeung2008}
\begin{equation}
  \begin{aligned}
    \bh(V)-\bh(V\setminus\{i\})&\geq 0,\\
    \bh(Ki)+\bh(Kj)-\bh(K)-\bh(Kij)&\geq 0.
  \end{aligned}
  \label{eq:elemental}
\end{equation}
Here $i\in V$ in the first line. In the second, $i,j$ are distinct
vertices and $K\subseteq V\setminus\{i,j\}$. We write $Ki$ for
$K\cup\{i\}$, $Kij$ for $K\cup\{i,j\}$, and $\bh(i)$ for $\bh(\{i\})$.

\subsection{Polymatroids, matroids, and linear representations}
\label{sec:polymatroids}

The restriction $\bh|_W$ of a polymatroid $\bh$ to $W\subseteq V$
agrees with $\bh$ on every subset of $W$. An element $v$ is a
\emph{loop} if $\bh(v)=0$. Extending a polymatroid $\bg$ on $W$ by
loops outside $W$ gives the function $A\mapsto\bg(A\cap W)$.
For a partition $V=V_1\sqcup\cdots\sqcup V_k$ and polymatroids $\bh_s$
on $V_s$, their \emph{direct sum} is
\[
  \left(\bigoplus_{s=1}^k\bh_s\right)(A)
     =\sum_{s=1}^k\bh_s(A\cap V_s).
\]
The \emph{contraction} of $\bh$ by $U\subseteq V$ is the polymatroid
on $V\setminus U$ defined by
\begin{equation}
  (\bh/U)(A)=\bh(A\cup U)-\bh(U).
  \label{eq:contraction}
\end{equation}
All these operations preserve integer and rational values.

For pairwise disjoint $A,B,U\subseteq V$, write
\[
 I_{\bh}(A;B\mid U)
   =(\bh/U)(A)+(\bh/U)(B)-(\bh/U)(A\cup B),\qquad
 I_{\bh}(A;B)=I_{\bh}(A;B\mid\varnothing).
\]
The second inequality in~\eqref{eq:elemental} states that
$I_{\bh}(i;j\mid K)\geq0$. Submodularity implies that
$I_{\bh}(A;B\mid U)$ is nonnegative and, for fixed $U$, nondecreasing
in either of its first two arguments.

A \emph{matroid} $M$ on $\Omega$ is an integer-valued polymatroid
whose rank function $\br_M$ satisfies $\br_M(x)\leq 1$ for every
$x\in\Omega$. The uniform matroid $U_{k,n}$ has rank function
$A\mapsto\min\{k,|A|\}$ on $n$ elements. In particular, for
$\varnothing\ne J\subseteq V$, the rank-one matroid supported on $J$
has rank function
\begin{equation}
  \urank_J(A)=\one_{\{A\cap J\ne\varnothing\}}.
  \label{eq:coverage}
\end{equation}

A set $B$ is independent in $M$ if $\br_M(B)=|B|$. A basis of
$D\subseteq\Omega$ is a maximal independent subset of $D$. Every
independent subset of $D$ extends to a basis of $D$. The closure
$\cl_M(D)$ consists of the elements $x$ for which
$\br_M(Dx)=\br_M(D)$. If $B\subseteq D$ and $\br_M(B)=\br_M(D)$,
then $B$ and $D$ have the same closure. In particular,
$\br_M(B\cup X)=\br_M(D\cup X)$ for every $X\subseteq\Omega$
\cite[Sections~1.2--1.4]{Oxley}.

Grouping disjoint blocks $\Omega_v\subseteq\Omega$ gives an
integer-valued polymatroid on $V$ with ranks
$\bh(A)=\br_M(\bigcup_{v\in A}\Omega_v)$
\cite[Section~2.5]{uc:Csirmaz2021}. Conversely, the \emph{free expansion},
also called the \emph{natural matroid}, gives such a description for
every integer-valued polymatroid~\cite{Helgason1974,Nguyen1978,BoninChunFife2023}.

A polymatroid $\bh$ is \emph{linearly representable} over a field
$\mathbb K$ if there are subspaces $L_v$, $v\in V$, of a common
finite-dimensional vector space $W$ over $\mathbb K$ such that
\[
  \bh(A)=\dim_{\mathbb K}\left(\sum_{v\in A}L_v\right)
           \qquad(A\subseteq V).
\]
The empty sum is the zero subspace. Direct sums of ambient spaces
allow us to add representations over the same field. For example,
assigning a fixed line to the elements of $J$ and the zero subspace to
all other elements represents $\urank_J$ over any field. The same holds
for every nonnegative integer combination of these rank functions.

\Needspace{7\baselineskip}
The following lemma explains how linear representations yield
Shannon-tightness.

\begin{representationlemma}
\leavevmode\phantomsection\label{lem:representation}%
Let $F$ be a face of $\Gamma_n$. If every integer-valued polymatroid in
$F$ is linearly representable over a finite field, then
$F\subseteq\overline{\Gamma_n^*}$.
\end{representationlemma}

\begin{proof}
Choose an integer-valued generator $\bh$ on each extreme ray of $F$.
For such a generator, take a representation $(L_v:v\in V)$ in a space
$W$ over $\FF_q$. Let $Z$ be uniform on the dual space $W^*$ and put
$X_v=Z|_{L_v}$. The joint restriction map on $A$ has kernel equal to the
annihilator of $\sum_{v\in A}L_v$. Its image has size $q^{\bh(A)}$, and
all fibres have equal size. Hence
\begin{equation}
  H(X_A)=(\log_2 q)\bh(A)\qquad(A\subseteq V).
  \label{eq:linear-entropy}
\end{equation}
Each extreme ray of $F$ thus contains a nonzero entropy function.
Since $\overline{\Gamma_n^*}$ is a convex cone, it contains $F$.
\end{proof}

The field may depend on $\bh$. Although the proof uses only one
generator per ray, our constructions represent every integer-valued
polymatroid in each of these faces. In particular, a representation over
$\FF_2$ gives $\bh\in\Gamma_n^*$ directly by~\eqref{eq:linear-entropy}.

\subsection{MRF faces}
\label{sec:markov-faces}

For $U\in\mathcal U_G$, put $k=s(U)$. Conditional mutual independence
of $X_{V_1},\ldots,X_{V_k}$ given $X_U$ is equivalent to the equality
\begin{equation}
  \sum_{s=1}^k\bh(V_s\cup U)=\bh(V)+(k-1)\bh(U)
  \label{eq:cutset}
\end{equation}
for the entropy function $\bh$ of $\mathbf X$. Let $\Phi_U$ denote
the subspace defined by~\eqref{eq:cutset}, and set
\[
  \Phi_G=\bigcap_{U\in\mathcal U_G}\Phi_U,\qquad
  F_G=\Gamma_n\cap\Phi_G.
\]
For every polymatroid, subadditivity of $\bh/U$ bounds the right-hand
side of~\eqref{eq:cutset} by the left-hand side. Thus $F_G$ is a face, which we call
the \emph{MRF face} of $G$. In particular, $F_{K_n}=\Gamma_n$ because
$K_n$ has no cutsets. For an edgeless graph, $F_G$ is generated by
the singleton rank functions $\urank_{\{v\}}$, $v\in V$
\cite{uc:MatusCsirmaz2016}.

\begin{lemma}\label{lem:cutset}
Let $\bh\in F_G$ and $U\subseteq V$. If $V_1,\ldots,V_k$ are the
vertex sets of the components of $G\setminus U$, then
\begin{equation}
  (\bh/U)(A)=\sum_{s=1}^k(\bh/U)(A\cap V_s)
       \qquad(A\subseteq V\setminus U).
  \label{eq:cutset-direct-sum}
\end{equation}
\end{lemma}

\begin{proof}
For $k\leq 1$ the identity is immediate. Otherwise, put $\bg=\bh/U$
and $W=V\setminus U$. By~\eqref{eq:cutset},
$\bg(W)=\sum_s\bg(V_s)$. For each $s$, subadditivity gives
\[
  \bg(W)\leq\bg(V_s)+\bg(W\setminus V_s)
     \leq\sum_{t=1}^k\bg(V_t)=\bg(W).
\]
Hence $I_{\bg}(V_s;W\setminus V_s)=0$. Setting $A_s=A\cap V_s$ and
using monotonicity of mutual information gives
$I_{\bg}(A_s;A_1\cup\cdots\cup A_{s-1})=0$ for $s\geq2$.
Summing these identities proves~\eqref{eq:cutset-direct-sum}.
\end{proof}

For pairwise disjoint $A,B,S\subseteq V$, we say that $S$
\emph{separates} $A$ from $B$ if no component of $G\setminus S$ meets
both sets. For $\bh\in\Gamma_n$, we have
\begin{equation}
  \bh\in F_G
  \quad\Longleftrightarrow\quad
  I_{\bh}(A;B\mid S)=0\ \text{whenever $S$ separates $A$ from $B$ in $G$}.
  \label{eq:FG}
\end{equation}
Indeed, the forward implication follows from Lemma~\ref{lem:cutset}
with $U=S$. Conversely, applying the separation equalities to each
component of $G\setminus U$ and the union of the preceding components
gives~\eqref{eq:cutset}.

If $G_1,\ldots,G_k$ are the connected components of $G$,
Lemma~\ref{lem:cutset} with $U=\varnothing$ and~\eqref{eq:FG} yield
\begin{equation}
  F_G=\bigoplus_{s=1}^k F_{G_s}.
  \label{eq:components}
\end{equation}
Indeed, each component restriction satisfies the corresponding
separation equalities, and every direct sum of such restrictions
satisfies the equalities for $G$. Since almost entropicity is preserved
under direct sums and restrictions, $G$ is Shannon-tight if and only if
each component is Shannon-tight.

\section{Classification by generalized graph minors}
\label{sec:classification}

\subsection{Generalized graph minors}
\label{sec:generalized-minors}

A \emph{generalized graph minor} of $G$ is a graph isomorphic to one
obtained from $G$ by a possibly empty sequence of ordinary minor
operations and vertex eliminations. The minor is \emph{proper} if it is
not isomorphic to $G$. Write $\operatorname{Elim}_v(G)$ for the graph
obtained by eliminating $v$.

To pass Shannon-tightness from a graph to a minor, we work backwards
through the sequence of operations. At each step we extend a
polymatroid on the smaller graph while preserving the Markov equalities
of the larger one.

\begin{theorem}\label{uc:lem:minor-lift}
Let $H$ be a generalized graph minor of $G$. Up to relabelling, every
$\bh\in F_H$ is the restriction of some $\bg\in F_G$. The extension
can be chosen to preserve integer and rational values. In particular,
if $G$ is Shannon-tight, then so is $H$.
\end{theorem}

\begin{proof}
We treat subgraphs, edge contractions, and vertex eliminations.
Each construction has the form $\bg(A)=\bh(\sigma(A))$, where
$\sigma$ preserves unions and maps $\varnothing$ to $\varnothing$.
Such a map is monotone and satisfies
$\sigma(A\cap B)\subseteq\sigma(A)\cap\sigma(B)$. Thus $\bg$ is
normalized and monotone, and
\[
 \begin{aligned}
  \bg(A)+\bg(B)
    &\geq\bh(\sigma(A)\cup\sigma(B))+\bh(\sigma(A)\cap\sigma(B))\\
    &\geq\bg(A\cup B)+\bg(A\cap B).
 \end{aligned}
\]
It remains to check the restriction and the separation equalities.
Fix pairwise disjoint $A,B,S\subseteq V(G)$ such that $S$ separates
$A$ from $B$ in $G$.

\smallskip
\noindent\emph{Subgraphs.}
Suppose $H$ is a subgraph of $G$ on $W\subseteq V(G)$. Set
$\sigma(X)=X\cap W$, so that $\bg$ extends $\bh$ by loops. Every
path in $H$ is a path in $G$. Consequently,
\[
  I_{\bg}(A;B\mid S)
   = I_{\bh}(A\cap W;B\cap W\mid S\cap W)=0.
\]

\noindent\emph{Edge contraction.}
Suppose $H=G/uv$, with $w$ the contracted vertex. Let $\pi$ map $u,v$
to $w$ and fix the other vertices. Taking $\sigma(X)=\pi(X)$ gives
\begin{equation}
  \bg(X)=\bh(\pi(X)).
  \label{uc:eq:minor-lift}
\end{equation}
This replaces $w$ by two parallel copies~\cite[Section~2.4 of the
preprint]{uc:MatusCsirmaz2016}. Deleting $v$ and relabelling $u$ as
$w$ recovers $\bh$. Put
\[
 S'=\pi(S),\qquad A'=\pi(A)\setminus S',\qquad B'=\pi(B)\setminus S'.
\]
An element of $A'\cap B'$ would force $A$ and $B$ to contain opposite
endpoints of $uv$, contrary to separation. Any path from $A'$ to $B'$
in $H\setminus S'$ lifts to a walk from $A$ to $B$ in $G\setminus S$.
Indeed, if the path uses $w$, both $u$ and $v$ lie outside $S$, and
the edge $uv$ connects the endpoints needed to lift the path. Hence
$S'$ separates $A'$ from $B'$, and
\[
  I_{\bg}(A;B\mid S)=I_{\bh}(A';B'\mid S')=0.
\]

\noindent\emph{Vertex elimination.}
Suppose $H=\operatorname{Elim}_v(G)$. Write $W=V(G)\setminus\{v\}$
and $N=N_G(v)$. Replace $v$ by its neighbourhood in every set that
contains it, leaving all other sets unchanged. This gives
\begin{equation}
  \bg(X)=\bh(X),\qquad \bg(Xv)=\bh(X\cup N)
  \qquad(X\subseteq W).
  \label{eq:elimination-extension}
\end{equation}
For an entropy function, this extension assigns the joint variable
$X_N$ to vertex $v$. For a polymatroid, it adjoins $v$ parallel to
$N$~\cite[Section~2.4 of the preprint]{uc:MatusCsirmaz2016}.

If $v\in S$, put
\[
  S_0=(S\setminus\{v\})\cup N,\qquad
  A_0=A\setminus N,\qquad B_0=B\setminus N.
\]
All new edges in $H$ have both endpoints in $N$. Thus every path in
$H\setminus S_0$ is a path in $G\setminus S$, so $S_0$ separates
$A_0$ from $B_0$ in $H$. If $v\notin S$, put $S_0=S$ and replace $v$,
wherever it occurs in $A$ or $B$, by $N\setminus S$ to obtain $A_0,B_0$.
Since all vertices in $N\setminus S$ belong to the component of
$G\setminus S$ containing $v$, the sets $A_0$ and $B_0$ still meet
disjoint collections of components. Any new edge $xy$ of $H\setminus S$
can be replaced by the walk $x,v,y$ in $G\setminus S$. Hence $S_0$
again separates $A_0$ from $B_0$ in $H$. In both cases,
\[
  I_{\bg}(A;B\mid S)=I_{\bh}(A_0;B_0\mid S_0)=0.
\]

Each extension uses only values of $\bh$ and belongs to $F_G$
by~\eqref{eq:FG}. Applying the extensions in reverse order proves the
first two assertions. The last follows because restriction and
relabelling preserve almost entropicity.
\end{proof}

\subsection{Generalized forbidden minors}
\label{sec:obstructions}

A \emph{generalized forbidden minor} for Shannon-tightness is a graph
that fails to be Shannon-tight although all its proper generalized
minors are Shannon-tight. We first show that the diamond fails to be
Shannon-tight. We then identify the graphs that exclude it.

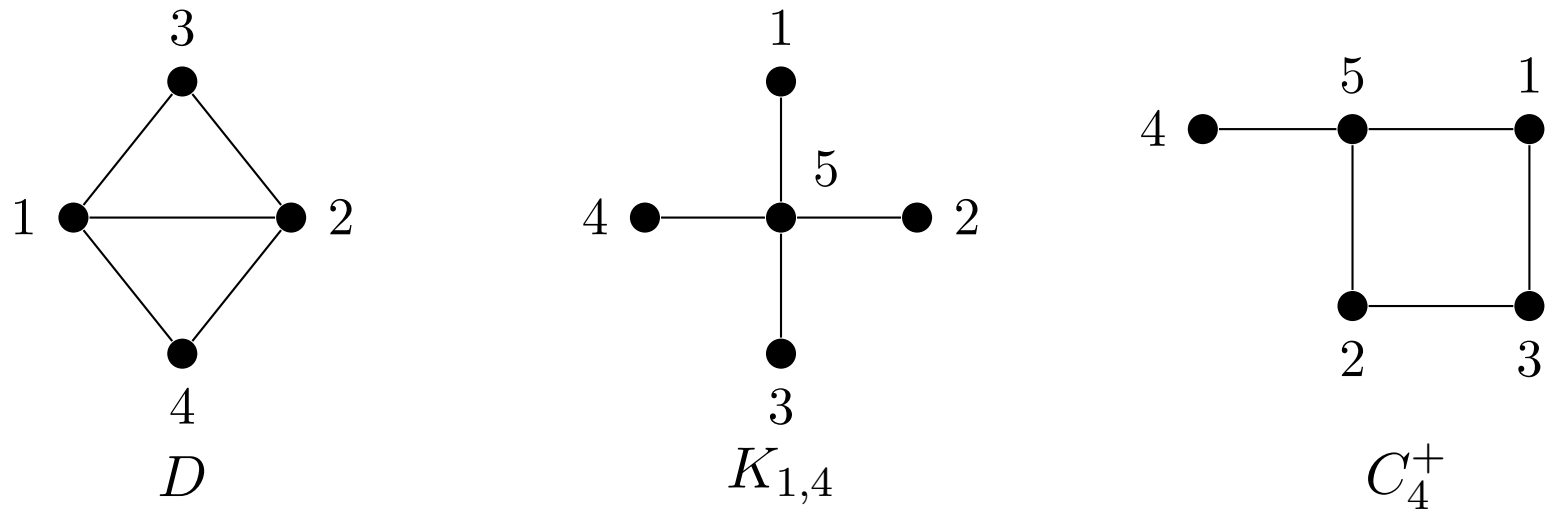
\begin{figure}[!htb]
\centering
\begin{tikzpicture}[scale=0.90,
  dot/.style={circle,fill=black,inner sep=2pt},every label/.style={font=\small}]
 \begin{scope}[xshift=0cm]
  \node[dot,label=left:$1$] (d1) at (-.8,0) {};
  \node[dot,label=right:$2$] (d2) at (.8,0) {};
  \node[dot,label=above:$3$] (d3) at (0,1) {};
  \node[dot,label=below:$4$] (d4) at (0,-1) {};
  \draw (d1)--(d2) (d1)--(d3)--(d2) (d1)--(d4)--(d2);
  \node at (0,-1.9) {$D$};
 \end{scope}
 \begin{scope}[xshift=4.4cm]
  \node[dot,label=above right:$5$] (s5) at (0,0) {};
  \node[dot,label=above:$1$] (s1) at (0,1) {};
  \node[dot,label=right:$2$] (s2) at (1,0) {};
  \node[dot,label=below:$3$] (s3) at (0,-1) {};
  \node[dot,label=left:$4$] (s4) at (-1,0) {};
  \draw (s1)--(s5)--(s2) (s3)--(s5)--(s4);
  \node at (0,-1.9) {$K_{1,4}$};
 \end{scope}
 \begin{scope}[xshift=9cm]
  \node[dot,label=above:$5$] (q5) at (-.4,.65) {};
  \node[dot,label=above:$1$] (q1) at (.9,.65) {};
  \node[dot,label=below:$3$] (q3) at (.9,-.65) {};
  \node[dot,label=below:$2$] (q2) at (-.4,-.65) {};
  \node[dot,label=left:$4$] (q4) at (-1.5,.65) {};
  \draw (q5)--(q1)--(q3)--(q2)--(q5)--(q4);
  \node at (0,-1.9) {$C_4^+$};
 \end{scope}
\end{tikzpicture}
\caption{Eliminating vertex $5$ gives $K_4$ in the star and $D$ in the four-cycle with a pendant edge. Deleting the edge $\{3,4\}$ from $K_4$ gives $D$.}
\label{fig:obstructions}
\end{figure}

Label $D$ as in Figure~\ref{fig:obstructions}, so that $3$ and $4$ form
its only nonadjacent pair. The other two graphs in the figure are the
star $K_{1,4}$ and the graph $C_4^+$ obtained by attaching a pendant
edge to a four-cycle.

\begin{proposition}[The diamond obstruction]\label{prop:obstructions}
The face $F_D$ contains a polymatroid that is not almost entropic.
Consequently, any graph with $D$ as a generalized minor fails to be
Shannon-tight.
\end{proposition}

\begin{proof}
Consider the function on $V(D)=\{1,2,3,4\}$ given by
\begin{equation}
  \bnu(A)=
  \begin{cases}
    0,& A=\varnothing,\\
    2,& |A|=1,\\
    4,& A=\{1,2\},\\
    3,& |A|=2\text{ and } A\ne\{1,2\},\\
    4,& |A|\geq 3.
  \end{cases}
  \label{eq:vamos-table}
\end{equation}
This polymatroid is obtained by grouping the four standard pairs
$\Omega_1,\ldots,\Omega_4$ of the V\'amos matroid $V_8$ so that
$\Omega_1\cup\Omega_2$ has rank four~\cite{uc:Farras2012}.
Indeed, $\bnu(A)=\br_{V_8}(\bigcup_{i\in A}\Omega_i)$. One can also
check~\eqref{eq:elemental} directly. All full-conditioning increments
vanish, and each elemental conditional mutual information is zero or one.

The only nontrivial separation equality of $D$ holds because
\[
  I_{\bnu}(3;4\mid\{1,2\})=4+4-4-4=0.
\]
Thus $\bnu\in F_D$. On the other hand, the Zhang--Yeung inequality
\cite[Theorem~3]{ZhangYeung1998} and continuity imply that every
almost-entropic function on four variables satisfies
\begin{equation}
 \begin{aligned}
  2I_{\bh}(3;4)\leq{}&
   I_{\bh}(1;2)+I_{\bh}(1;\{3,4\})\\
   &+3I_{\bh}(3;4\mid 1)+I_{\bh}(3;4\mid 2).
 \end{aligned}
 \label{eq:ZY}
\end{equation}
For $\bnu$, the left-hand side equals $2$ and the right-hand side
equals $1$. Hence $\bnu\notin\overline{\Gamma_4^*}$. The second
assertion follows from Theorem~\ref{uc:lem:minor-lift}.
\end{proof}

The labelling in Figure~\ref{fig:obstructions} gives the reductions
\begin{equation}
  K_{1,4}\xrightarrow{\text{eliminate }5}K_4
     \xrightarrow{\text{delete }\{3,4\}}D,\qquad
  C_4^+\xrightarrow{\text{eliminate }5}D.
  \label{eq:star-square-reductions}
\end{equation}
Thus $D$, $K_{1,4}$, and $C_4^+$ are all obstructions under ordinary
minor operations. The next theorem shows that this list is complete.

\subsection{The classification theorem}
\label{sec:main-theorem}

For nonnegative integers $\ell_1,\ell_2,\ell_3$, let
$S(\ell_1,\ell_2,\ell_3)$ be the union of three paths of lengths
$\ell_1,\ell_2,\ell_3$ with a common endpoint $v_0$ and no other
shared vertices. A path of length zero contributes only $v_0$. This
notation includes paths and the one-vertex tree. To form
$\Delta(\ell_1,\ell_2,\ell_3)$, start with the disjoint union of a
triangle and three paths of lengths $\ell_1,\ell_2,\ell_3$. Identify
one endpoint of the $i$th path with the $i$th vertex of the triangle.
A path of length zero adds no vertex or edge. In particular,
$\Delta(0,0,0)=C_3$.

\begin{theorem}[Classification]\label{thm:classification}
For a finite simple graph $G$, the following conditions are equivalent.
\begin{enumerate}[label=\textup{(\roman*)},ref=\textup{(\roman*)}]
  \item $G$ is Shannon-tight.
  \item Each connected component of $G$ belongs to one of the following
  three families.\label{class:components}
  \begin{itemize}[leftmargin=1.5em,topsep=0.25em,itemsep=0.12em]
    \item Trees $S(\ell_1,\ell_2,\ell_3)$ with at most three leaves.
    \item Cycles $C_n$ of length $n\geq 3$.
    \item Triangles with attached paths $\Delta(\ell_1,\ell_2,\ell_3)$ with
    $\ell_1+\ell_2+\ell_3\geq 1$.
  \end{itemize}
  \item $G$ has no generalized minor isomorphic to $D$.
  \item $G$ has no ordinary minor isomorphic to $D$, $K_{1,4}$, or $C_4^+$.\label{class:ordinary}
\end{enumerate}
Moreover, when these conditions hold, every integer-valued
$\bh\in F_G$ is linearly representable over a finite field, and every
rational-valued $\bh\in F_G$ has a positive integer multiple with
such a representation.
\end{theorem}

\begin{proof}
Proposition~\ref{prop:obstructions} gives (i)$\Rightarrow$(iii),
and~\eqref{eq:star-square-reductions} gives (iii)$\Rightarrow$(iv).

\smallskip
\noindent\emph{(iv)$\Rightarrow$(ii).}
Fix a connected component $H$ of $G$. Two observations restrict its
structure. First, every connected vertex set in $H$ has at most three
neighbours outside it. Otherwise, contracting the set to a single vertex
and retaining four incident edges gives a $K_{1,4}$ minor. In particular,
the maximum degree is at most three. Second, every cycle of length at
least four spans $H$. Otherwise an edge would join the cycle to an outside vertex.
Keeping the cycle and this edge and contracting the cycle to length
four would give a $C_4^+$ minor.

\smallskip
\noindent\emph{Trees.}
If $H$ is a tree, the path between two vertices of degree three would
have four distinct neighbours outside it, two at each endpoint. Thus
$H$ is a path, possibly a single vertex, or consists of three paths
meeting at its unique vertex of degree three. These are precisely the
trees with at most three leaves. Indeed, for a tree on at least two
vertices, the degree sum formula gives
\[
  \#\{\text{leaves}\}
   =2+\sum_{v:\,\deg(v)\geq 3}\bigl(\deg(v)-2\bigr).
\]

\noindent\emph{Exactly one cycle.}
Let $C$ be the unique cycle. If $C$ spans $H$, then $H=C$, since any
chord would give a second cycle. Otherwise $C$ is a triangle. Each
component outside $C$ is a tree joined to $C$ by a single edge, and
at most one such edge is incident with each triangle vertex. Suppose
one of the attached trees branches at $x$, and let $v$ be its
attachment vertex on $C$. The other two triangle vertices and two
neighbours of $x$ farther from $C$ are four distinct neighbours outside
the $v$--$x$ path. This is impossible. All attachments are therefore
paths, giving $\Delta(\ell_1,\ell_2,\ell_3)$.

\smallskip
\noindent\emph{At least two cycles.}
A cycle of length at least four would span $H$, so another cycle would
force a chord. The chord divides the spanning cycle into two arcs, each
of length at least two. Retain the cycle and the chord, then shorten
each arc to length two. The resulting minor is $D$.

It remains to consider two distinct triangles. If they share an edge,
their union is $D$. Otherwise, a shortest path joining them has four
distinct neighbours outside it, two in each triangle. This includes
the case in which the path consists of a single shared vertex. Both
possibilities contradict (iv), completing the proof of (ii).

\smallskip
\noindent\emph{(ii)$\Rightarrow$(i) and linear representability.}
Theorems~\ref{thm:tree-main}, \ref{thm:cycle-main},
and~\ref{uc:thm:triangle-paths} establish Shannon-tightness for the
three families in (ii). Equation~\eqref{eq:components} then gives (i).

To represent an integer-valued $\bh\in F_G$ over a single finite
field, first represent each component restriction over $\CC$.
Theorems~\ref{thm:tree-main} and~\ref{uc:thm:triangle-paths} allow any
field, and the cycle construction in Theorem~\ref{thm:cycle-main}
gives a real representation, which extends to $\CC$. Take the direct
sum over $\CC$ and apply Lemma~\ref{lem:finite-field-transfer} once
to the resulting representation. Clearing denominators proves the
rational-valued assertion.
\end{proof}

The equivalence of (i) and (iii) proves Theorem~\ref{thm:intro-diamond}.
The tree case of (ii) proves Theorem~\ref{lem:intro-trees}.

\section{Linear representations of the three graph families}
\label{sec:proofs}

We now prove the representation results used in
Theorem~\ref{thm:classification}. By the \replemma{} in
Section~\ref{sec:polymatroids}, each construction also establishes
Shannon-tightness. The tree construction works over any prescribed
field. We treat cycles by geometric Dilworth truncation and then
transfer the tree construction to triangles with attached paths.

\subsection{Three-branch trees}
\label{sec:tree-proof}

Let $T=S(\ell_1,\ell_2,\ell_3)$ have vertex set $V$ and root $v_0$,
the common endpoint of the three paths.

\begin{theorem}[Three-branch trees]\label{thm:tree-main}
The tree $T$ is Shannon-tight. Every integer-valued $\bh\in F_T$ is
linearly representable over every field and is entropic in bits.
Every rational-valued $\bh\in F_T$ has a positive integer multiple
with these properties.
\end{theorem}

We decompose a polymatroid at the root into two summands. In the first,
the root is a loop and the three branches form a direct sum of paths.
In the second, the root has full rank. On each branch, the selected
vertex nearest the root then determines the contribution of that entire
branch to the rank of a set. We encode the resulting rank data in a
three-dimensional matricube and realize them by three complete flags.

\subsubsection{Decomposition at the root}
\label{tr:sec:structure}

If $\ell_i=0$, attach a new leaf to $v_0$ for each such $i$. Every
polymatroid on the original face extends by loops to the new face
by Theorem~\ref{uc:lem:minor-lift}. Restricting a representation back
to $V$ recovers the original ranks. We may therefore assume that
$\ell_i\geq1$ for all three branches. Write
$P_i=\{v_{i,1},\ldots,v_{i,\ell_i}\}$, with the vertices numbered in
order of increasing distance from $v_0$.

\begin{proposition}[Root decomposition]\label{tr:thm:root-decomposition}
For $\bh\in F_T$ and $A\subseteq V$, define
\begin{equation}
  \bh^{(0)}(A)=\bh(Av_0)-\bh(v_0),\qquad
  \bh^{(1)}(A)=\bh(A)-\bh^{(0)}(A).
  \label{tr:eq:root-decomposition}
\end{equation}
Both summands belong to $F_T$. The first is the direct sum of a loop
at $v_0$ and three polymatroids on the respective branch paths, each
satisfying the Markov equalities of its path. The second satisfies
$\bh^{(1)}(v_0)=\bh^{(1)}(V)=\bh(v_0)$.
\end{proposition}

\begin{proof}
The first summand is the contraction of $\bh$ by $\{v_0\}$, extended
by a loop at $v_0$. If $S$ separates $A$ from $B$ in $T$, then
\[
 I_{\bh^{(0)}}(A;B\mid S)
   =I_{\bh}(A\setminus\{v_0\};B\setminus\{v_0\}\mid Sv_0)=0.
\]
Thus $\bh^{(0)}\in F_T$, and Lemma~\ref{lem:cutset} gives the direct
sum. Since the unique path between two vertices of $P_i$ lies in
$P_i$, every separation within that branch is also a separation in $T$.

For the second summand, write
\[
  \bh^{(1)}(A)=\bh(A)+\bh(v_0)-\bh(Av_0).
\]
This function vanishes at $\varnothing$, takes values in
$[0,\bh(v_0)]$, and equals $\bh(v_0)$ on every set containing $v_0$.
For $v_0\notin A$ it equals $I_{\bh}(A;v_0)$, so it is monotone.

The key point is submodularity of the difference in
\eqref{tr:eq:root-decomposition}. Let $x,y$ be distinct vertices and
$K\subseteq V\setminus\{x,y\}$. If $v_0\in K$, then
$I_{\bh^{(1)}}(x;y\mid K)=0$. If $x=v_0$, this quantity is
$\bh^{(1)}(Ky)-\bh^{(1)}(K)\geq0$. The case $y=v_0$ is symmetric.
For $v_0\notin K\cup\{x,y\}$, we have
\begin{equation}
 I_{\bh^{(1)}}(x;y\mid K)
  =I_{\bh}(x;y\mid K)-I_{\bh}(x;y\mid Kv_0).
 \label{tr:eq:root-elemental}
\end{equation}
If $x$ and $y$ lie on different branches, the second term vanishes by
separation at $v_0$. If they lie on the same branch, take $x$ closer
to $v_0$. Expanding the right-hand side of~\eqref{tr:eq:root-elemental}
in the other order gives
\[
 I_{\bh}(v_0;y\mid K)-I_{\bh}(v_0;y\mid Kx)
    =I_{\bh}(v_0;y\mid K)\geq0,
\]
since $x$ separates $v_0$ from $y$. Thus $\bh^{(1)}$ is a polymatroid.
The Markov equalities are linear, so $\bh^{(1)}=\bh-\bh^{(0)}$
satisfies them as well.
\end{proof}

\begin{remark}
The same proof applies to one or two paths meeting at a chosen root,
in particular to a path rooted at an endpoint. The separation argument
in~\eqref{tr:eq:root-elemental} is essential. Subtracting a contraction
extended by loops from a general polymatroid need not preserve
submodularity.
\end{remark}

\begin{corollary}[Root dichotomy]\label{tr:cor:root}
If $\bh$ spans an extreme ray of $F_T$, then either $\bh(v_0)=0$ or
$\bh(v_0)=\bh(V)$. In the first case all nonloops lie on one branch.
\end{corollary}

\begin{proof}
If $0<\bh(v_0)<\bh(V)$, both summands in
Proposition~\ref{tr:thm:root-decomposition} are nonzero, and their
values at $v_0$ rule out proportionality. If $\bh(v_0)=0$, then
$\bh=\bh^{(0)}$. Each branch summand, extended by loops, lies in
$F_T$ by Theorem~\ref{uc:lem:minor-lift}. Extremality permits only one
nonzero summand.
\end{proof}

\begin{proposition}[Branch closure]\label{tr:thm:branch-closure}
Suppose $\bh\in F_T$ and $\bh(v_0)=\bh(V)$. For $1\leq j\leq\ell_i$,
write $P_{i,j}=\{v_{i,j},\ldots,v_{i,\ell_i}\}$. Then
\begin{equation}
  \bh(P_{i,j})=\bh(v_{i,j}),\qquad
  \bh(K\cup P_{i,j})=\bh(Kv_{i,j})\quad(K\subseteq V).
  \label{tr:eq:branch-closure}
\end{equation}
In particular, $\bh(v_{i,1})\geq\cdots\geq\bh(v_{i,\ell_i})$.
\end{proposition}

\begin{proof}
The assertion is immediate for $j=\ell_i$. Otherwise let $x=v_{i,j}$
and write $V_{\rm in},V_{\rm out}$ for the two components of
$T\setminus\{x\}$, with $v_0\in V_{\rm in}$. The cutset equality gives
\[
 \bh(V_{\rm out}\cup\{x\})+\bh(V_{\rm in}\cup\{x\})
    =\bh(V)+\bh(x).
\]
The second term on the left equals $\bh(V)$ because the root has full
rank. This proves the first identity. Submodularity ensures that
adjoining the remaining vertices of $P_{i,j}$ to $\{x\}$ still has
zero rank increment after adjoining $K$. The rank ordering follows from
the nesting of the sets $P_{i,j}$.
\end{proof}

The full-rank hypothesis is necessary. On a branch of length at least
two, the rank-one function supported on its leaf has rank zero at
the preceding vertex but rank one on the two-vertex tail. This function
belongs to $F_T$. More generally, if $T[J]$ is connected, then
$\urank_J\in F_T$. A separating set either meets $J$ or leaves it in
one component, so~\eqref{eq:FG} holds in either case.

\subsubsection{The path summands}
\label{tr:sec:paths}

For Markov chains the interval structure of the $I$-measure is
classical~\cite{KawabataYeung1992}. The atoms supported on intervals
have nonnegative weights, and all other atoms vanish
\cite[Section~12.4, Lemma~12.29 and Theorem~12.30]{Yeung2008}.
Yeung~\cite[p.~321]{Yeung2008} traces this result to Kawabata's
master's thesis~\cite{Kawabata1980}. The following direct proof applies
to every real-valued polymatroid on the path face and keeps track of
integrality.

\begin{lemma}\label{tr:lem:path}
For a path $Q=w_1-\cdots-w_s$, every $\bh\in F_Q$ has a decomposition
\begin{equation}
  \bh=\sum_{1\leq a\leq b\leq s}
    \kappa_{ab}\,\urank_{\{w_a,\ldots,w_b\}},\qquad \kappa_{ab}\geq 0.
  \label{tr:eq:path-decomposition}
\end{equation}
The coefficients can be chosen integral for integer-valued $\bh$ and
rational for rational-valued $\bh$. Every extreme ray of $F_Q$ is
generated by a rank-one matroid supported on an interval.
\end{lemma}

\begin{proof}
We induct on $s$. For $s=1$, we have $\bh=\bh(w_1)\urank_{\{w_1\}}$.
For $s\geq2$, apply Proposition~\ref{tr:thm:root-decomposition} with
root $w_1$. The induction hypothesis decomposes $\bh^{(0)}$ on
$w_2-\cdots-w_s$, with $w_1$ adjoined as a loop.

For $\bh^{(1)}$, set $a_t=\bh^{(1)}(w_t)$ for $1\leq t\leq s$ and
$a_{s+1}=0$. Branch closure gives $a_1\geq\cdots\geq a_s\geq 0$.
If $w_m$ is the first vertex of a nonempty set $A$ in path order,
then $\bh^{(1)}(A)=a_m$. Hence
\[
  \bh^{(1)}=\sum_{t=1}^s(a_t-a_{t+1})\,\urank_{\{w_1,\ldots,w_t\}}.
\]
Indeed, precisely the terms with $t\geq m$ contribute to the rank of
$A$, and their coefficients sum to $a_m$. Combining the decompositions
proves~\eqref{tr:eq:path-decomposition}. Only differences of rank values
are used to form the coefficients, so integrality and rationality are
preserved. Each interval induces a connected subgraph of $Q$, and its
rank-one function therefore belongs to $F_Q$. The assertion about
extreme rays follows.
\end{proof}

\subsubsection{Free expansion and free extension}
\label{tr:sec:free-expansion}

Lemma~\ref{tr:lem:path} handles every branch of $\bh^{(0)}$ in the
root decomposition. We turn to the full-rank summand $\bh^{(1)}$,
which we denote by $\bh$ for the remainder of the construction.

\begin{proposition}\label{tr:thm:representation}
Let $\bh\in F_T$ be integer-valued and suppose $\bh(v_0)=\bh(V)=r$.
For every field $\mathbb K$, there are subspaces $U_v$ of
$W=\mathbb K^r$, $v\in V$, such that $U_{v_0}=W$ and
\[
  \bh(A)=\dim_{\mathbb K}\left(\sum_{v\in A}U_v\right)
  \qquad(A\subseteq V).
\]
\end{proposition}

We construct the representation in two stages. First we encode the
ranks of $\bh$ by the ranks of unions of prefixes of three ordered
bases in a matroid. We then replace those prefixes by subspaces in
three complete flags. Throughout the construction we assume $r>0$.

\smallskip
\noindent\emph{Nested bases along each branch.}
Fix an integer-valued $\bh\in F_T$ with $\bh(v_0)=\bh(V)=r$.
Choose pairwise disjoint blocks $\Omega_v$ of size $\bh(v)$, and put
\[
  \Omega=\bigsqcup_{v\in V}\Omega_v,\qquad
  \Omega_A=\bigcup_{v\in A}\Omega_v\quad(A\subseteq V).
\]
A loop has an empty block. Including the root block ensures that the
total rank is $r$ even if the branches together have smaller rank, as
happens for $\bh=\urank_{\{v_0\}}$.

The free expansion of $\bh$ is the matroid $M$ on $\Omega$ with rank
function~\cite{Helgason1974,Nguyen1978,BoninChunFife2023}
\[
  \br(B)=\min_{A\subseteq V}
       \bigl\{\bh(A)+|B\setminus\Omega_A|\bigr\}
       \qquad(B\subseteq\Omega).
\]
It satisfies $\br(\Omega_A)=\bh(A)$ for every $A\subseteq V$.
For each branch $i$ and position $j$, put
\[
  D_{i,j}=\Omega_{P_{i,j}}=\bigcup_{k=j}^{\ell_i}\Omega_{v_{i,k}},
  \qquad d_{i,j}=\bh(v_{i,j}).
\]
By Proposition~\ref{tr:thm:branch-closure},
$\br(D_{i,j})=\bh(P_{i,j})=d_{i,j}$. Starting at the leaf, choose a
basis of $D_{i,\ell_i}$ and extend it successively to bases of the
larger sets $D_{i,j}$. In this way we obtain three chains in the same
matroid,
\begin{equation}
  B_{i,\ell_i}\subseteq\cdots\subseteq B_{i,1},\qquad
  |B_{i,j}|=d_{i,j}\qquad(i=1,2,3).
  \label{tr:eq:nested-bases}
\end{equation}
Both $\Omega_{v_{i,j}}$ and $B_{i,j}$ are subsets of $D_{i,j}$ of
rank $d_{i,j}$. Hence
\[
  \cl_M(\Omega_{v_{i,j}})=\cl_M(D_{i,j})=\cl_M(B_{i,j}).
\]
Replacing each selected block by its corresponding basis preserves
the rank of their union. Therefore
\begin{equation}
  \bh(A)=\br\left(\bigcup_{v_{i,j}\in A}B_{i,j}\right)
  \qquad(A\subseteq V\setminus\{v_0\}).
  \label{tr:eq:basis-recovery}
\end{equation}

\noindent\emph{Completing the chains.}
The sets $B_{i,1}$ may have different sizes. To complete each of them
to a basis of size $r$ while keeping the three bases disjoint, add
$r-d_{i,1}$ new elements for each $i$ by successive free extensions.
Denote these three sets of new elements by $Q_i$ and the resulting
matroid by $\widehat M$, with rank function $\widehat{\br}$.
A free extension by $x$ leaves all old ranks unchanged and gives
\[
  \widehat{\br}(B\cup\{x\})
     =\min\{r,\widehat{\br}(B)+1\}
\]
for every set $B$ present before $x$ was added
\cite[Section~2, p.~67]{BoninDeMierNoy2003}. Thus the sets
$\widehat B_i=B_{i,1}\cup Q_i$ are pairwise disjoint bases of
$\widehat M$.

Order $\widehat B_i$ by listing $B_{i,\ell_i}$ first, then the elements
added at each successive step of~\eqref{tr:eq:nested-bases}, and finally
$Q_i$. Write $\widehat B_{i,u}$ for the first $u$ elements of this
ordered basis, with $\widehat B_{i,0}=\varnothing$. The ordering ensures
that
\begin{equation}
  \widehat B_{i,d_{i,j}}=B_{i,j}
       \qquad(1\leq j\leq\ell_i).
  \label{tr:eq:basis-prefixes}
\end{equation}
Equal ranks on the same branch give identical prefixes.

\subsubsection{Encoding the ranks in a matricube}
\label{tr:sec:matricube-flags}
\label{sec:matricubes}

By~\eqref{tr:eq:basis-recovery} and~\eqref{tr:eq:basis-prefixes},
it suffices to represent the ranks of unions of three prefixes, one
from each ordered basis. We need no representation of the entire
matroid $\widehat M$. A matricube records precisely the ranks we need.

For nonnegative integers $a_1,\ldots,a_d$, equip the box
$\mathcal B=\prod_{i=1}^d\{0,\ldots,a_i\}$ with the
coordinatewise order. Its meet $\bu\wedge\mathbf w$ and join
$\bu\vee\mathbf w$ are the coordinatewise minimum and maximum.
Write $\mathbf e_i$ for the $i$th unit vector. A \emph{matricube}
\cite[Definition~2.1]{AminiGierczak2024} has a rank function
$\bg:\mathcal B\to\ZZ_{\geq0}$ satisfying
\begin{equation}
 \begin{aligned}
   \bg(\mathbf 0)&=0,\\
   \bg(t\mathbf e_i)-\bg((t-1)\mathbf e_i)&\leq1
                      &&(1\leq t\leq a_i),\\
   \bg(\bu)&\leq\bg(\mathbf w)&&(\bu\leq\mathbf w),\\
   \bg(\bu)+\bg(\mathbf w)&\geq
     \bg(\bu\wedge\mathbf w)+\bg(\bu\vee\mathbf w).
 \end{aligned}
 \label{eq:matricube-definition}
\end{equation}
Its rank is $\bg(a_1,\ldots,a_d)$. It is \emph{simple} if all $a_i$
are positive and $\bg(t\mathbf e_i)=t$ along each axis.
When all $a_i=1$, the axioms in~\eqref{eq:matricube-definition}
reduce to the matroid rank axioms.
For the three ordered bases above, define
\[
  \widehat{\bg}(u_1,u_2,u_3)
  =\widehat{\br}\bigl(\widehat B_{1,u_1}
       \cup\widehat B_{2,u_2}\cup\widehat B_{3,u_3}\bigr),
  \qquad 0\leq u_1,u_2,u_3\leq r.
\]

\begin{lemma}\label{tr:lem:matricube}
The function $\widehat{\bg}$ is the rank function of a simple
matricube of rank $r$ on $\{0,\ldots,r\}^3$. For every
$A\subseteq V\setminus\{v_0\}$,
\begin{equation}
  \bh(A)=\widehat{\bg}(u_1,u_2,u_3),\qquad
  u_i=\max\bigl(\{d_{i,j}:v_{i,j}\in A\}\cup\{0\}\bigr).
  \label{tr:eq:embedded-rank-data}
\end{equation}
\end{lemma}

\begin{proof}
Write $B(\bu)=\bigcup_{i=1}^3\widehat B_{i,u_i}$.
Within each basis the prefixes are nested, and different bases are
disjoint. Hence
\[
  B(\bu)\cap B(\mathbf w)=B(\bu\wedge\mathbf w),\qquad
  B(\bu)\cup B(\mathbf w)=B(\bu\vee\mathbf w).
\]
Matroid submodularity now gives the last inequality
in~\eqref{eq:matricube-definition}. Normalization and monotonicity
follow from the corresponding properties of $\widehat{\br}$.
Every prefix is independent, so $\widehat{\bg}(t\mathbf e_i)=t$.
Each $\widehat B_i$ is a basis, giving
$\widehat{\bg}(r,r,r)=r$.

On branch $i$ the union of all selected prefixes is the longest
selected prefix, or the empty set when the branch is absent. Since
free extension preserved all old ranks,
\eqref{tr:eq:basis-recovery} and~\eqref{tr:eq:basis-prefixes} give
\eqref{tr:eq:embedded-rank-data}.
\end{proof}

\subsubsection{Three complete flags over an arbitrary field}
\label{sec:flags}

A \emph{complete flag} in an $r$-dimensional space $W$ is a chain
$0=F_0\subsetneq F_1\subsetneq\cdots\subsetneq F_r=W$ with
$\dim F_u=u$. Three complete flags give a simple matricube of rank $r$
by taking the dimensions of sums of one subspace from each flag
\cite[Proposition~2.6]{AminiGierczak2024}. We need the converse for
the rank table in Lemma~\ref{tr:lem:matricube}.

This question is closely related to the realizability of permutation
arrays. Amini and Gierczak~\cite[Theorem~7.1 and Section~8.2]{AminiGierczak2024}
relate simple matricubes on $\{0,\ldots,r\}^3$ of rank $r$ or $r+1$
to three-dimensional permutation arrays. Billey and
Vakil~\cite[Section~4]{BilleyVakil2005} attribute the realizability
result for three flags to Shapiro, Shapiro, and Vainshtein.
For the rank-$r$ case we give a direct construction that works over
any prescribed field, including $\FF_2$.

\begin{lemma}[Three flags]\label{lem:three-flags}
Let $r\geq1$ and let $\bg$ be the rank function of a simple matricube
of rank $r$ on $\{0,\ldots,r\}^3$. For every field $\mathbb K$, there
exist three complete flags $(A_i)_{i=0}^r$, $(B_j)_{j=0}^r$ and
$(C_k)_{k=0}^r$ in $W=\mathbb K^r$ such that
\begin{equation}
  \dim_{\mathbb K}(A_i+B_j+C_k)=\bg(i,j,k)
       \qquad(0\leq i,j,k\leq r).
  \label{tr:eq:sum-flags}
\end{equation}
\end{lemma}

\begin{proof}
By submodularity, a unit increment in any coordinate is nonincreasing
in each of the other two coordinates. On the corresponding axis the
increment is one by simplicity. Monotonicity and integrality therefore
make every unit increment either zero or one. Also, $\bg$ takes the
value $r$ whenever any coordinate equals $r$.

\smallskip
\noindent\emph{The first two flags.}
Choose any complete flag $(A_i)$ in $W$ and set $B_0=0$.
Suppose $\dim(A_i+B_{j-1})=\bg(i,j-1,0)$ for every $i$.
As $i$ increases from $0$ to $r$, the increments
$\bg(i,j,0)-\bg(i,j-1,0)$ start at one and end at zero.
Let $t$ be the first index with increment zero. Then
\[
  \bg(t,j-1,0)=\bg(t,j,0)
    \geq\bg(t-1,j,0)=\bg(t-1,j-1,0)+1.
\]
Hence we can choose $w\in(A_t+B_{j-1})\setminus(A_{t-1}+B_{j-1})$.
By nesting, $B_j=B_{j-1}+\langle w\rangle$ increases the dimension
of the sum with $A_i$ by one exactly when $i<t$. In particular,
$\dim B_j=j$. Induction gives~\eqref{tr:eq:sum-flags} for $k=0$
with $C_0=0$.

\smallskip
\noindent\emph{Extending the third flag.}
Fix $1\leq k\leq r$ and assume that~\eqref{tr:eq:sum-flags} holds at
$k-1$. Put
\[
 X_i=A_i+C_{k-1},\qquad Y_j=B_j+C_{k-1},\qquad S_{ij}=X_i+Y_j.
\]
Thus $\dim S_{ij}=\bg(i,j,k-1)$. Define
\[
 d_{ij}=\bg(i,j,k)-\bg(i,j,k-1),\qquad
 \mathcal D=\{(i,j):d_{ij}=1\}.
\]
We need a single vector $w$ outside $S_{ij}$ for $(i,j)\in\mathcal D$
and inside $S_{ij}$ for every other pair. The set $\mathcal D$ is
downward closed in the coordinatewise order. It contains $(0,0)$ and
contains no pair with $i=r$ or $j=r$.

Let $(p,q)$ be a maximal element of $\mathcal D$. The three increments
$d_{p+1,q}$, $d_{p,q+1}$ and $d_{p+1,q+1}$ vanish, whereas $d_{pq}=1$.
Applying submodularity to $(p+1,q,k)$ and $(p,q+1,k)$ gives
\[
 \dim S_{p+1,q}+\dim S_{p,q+1}
     \geq \dim S_{pq}+\dim S_{p+1,q+1}+1.
\]
Since $S_{p+1,q}+S_{p,q+1}=S_{p+1,q+1}$, their intersection strictly
contains $S_{pq}$. Choose $z$ in the intersection outside $S_{pq}$.
Write
\[
 z=x_++y=x+y_+,\qquad
 x_+\in X_{p+1},\quad x\in X_p,\quad y_+\in Y_{q+1},\quad y\in Y_q.
\]
Then $w_{pq}=x_+-x=y_+-y$ belongs to $X_{p+1}\cap Y_{q+1}$
and lies outside $S_{pq}$ because $z=w_{pq}+x+y$. In particular,
\begin{equation}
 w_{pq}\notin S_{pq},\qquad
 w_{pq}\in S_{ij}\quad\text{whenever }i>p\text{ or }j>q.
 \label{eq:corner-vector}
\end{equation}

\noindent\emph{Combining the vectors.}
Let $w$ be the sum of $w_{pq}$ over all maximal pairs in $\mathcal D$.
For $(i,j)\notin\mathcal D$ and every maximal $(p,q)$ we have $i>p$
or $j>q$, so all summands belong to $S_{ij}$.
At a maximal pair $(p,q)$, all other maximal pairs are incomparable
with $(p,q)$. By~\eqref{eq:corner-vector}, every summand except
$w_{pq}$ belongs to $S_{pq}$. Thus $w\notin S_{pq}$, over any field.
Each element of $\mathcal D$ lies below a maximal pair, so nesting
gives $w\notin S_{ij}$ throughout $\mathcal D$.

Set $C_k=C_{k-1}+\langle w\rangle$. Since $(0,0)\in\mathcal D$
and $S_{00}=C_{k-1}$, we have $\dim C_k=k$. For every $i,j$,
\[
 \dim(A_i+B_j+C_k)=\dim S_{ij}+d_{ij}=\bg(i,j,k).
\]
This completes the induction.
\end{proof}

\begin{proof}[Proof of Proposition~\ref{tr:thm:representation}]
For $r=0$ take every subspace to be zero. Otherwise apply
Lemma~\ref{lem:three-flags} to $\widehat{\bg}$ from
Lemma~\ref{tr:lem:matricube} over the prescribed field $\mathbb K$.
Denote the flags by $(F^1_u)$, $(F^2_u)$ and $(F^3_u)$. Set
\[
 U_{v_0}=W,\qquad U_{v_{i,j}}=F^i_{d_{i,j}}
       \quad (1\leq i\leq3,\ 1\leq j\leq\ell_i).
\]
If $v_0\notin A$, the sum on branch $i$ is $F^i_{u_i}$ with $u_i$
as in~\eqref{tr:eq:embedded-rank-data}, since the subspaces on a branch
are nested. Equations~\eqref{tr:eq:sum-flags} and
\eqref{tr:eq:embedded-rank-data} give
\[
  \dim_{\mathbb K}\left(\sum_{v\in A}U_v\right)
   =\widehat{\bg}(u_1,u_2,u_3)=\bh(A).
\]
If $v_0\in A$, the sum is $W$ and $\bh(A)=r$.
\end{proof}

\begin{proof}[Proof of Theorem~\ref{thm:tree-main}]
Fix a field $\mathbb K$ and an integer-valued $\bh\in F_T$.
Both summands in Proposition~\ref{tr:thm:root-decomposition} are
integer-valued. Represent $\bh^{(1)}$ by subspaces $U_v\subseteq W$
over $\mathbb K$ using Proposition~\ref{tr:thm:representation}.
By Lemma~\ref{tr:lem:path},
\[
  \bh^{(0)}=\sum_{I\in\Ical}\kappa_I\urank_I,\qquad
  \kappa_I\in\ZZ_{\geq0},
\]
where $\Ical$ consists of the nonempty intervals contained in a single
branch. For each $I$, take a separate space $W_I$ of dimension
$\kappa_I$ over $\mathbb K$. In the direct sum
$\mathcal W=W\oplus\bigoplus_{I\in\Ical}W_I$, assign to vertex $v$
the subspace
\[
   \mathcal U_v=U_v\oplus
        \bigoplus_{\substack{I\in\Ical\\v\in I}}W_I.
\]
Each $W_I$ contributes $\kappa_I$ exactly when $A$ meets $I$. Thus
\[
 \dim_{\mathbb K}\left(\sum_{v\in A}\mathcal U_v\right)
   =\bh^{(1)}(A)+\sum_{I\in\Ical}\kappa_I\urank_I(A)=\bh(A).
\]
The field was arbitrary. Taking $\mathbb K=\FF_2$
in~\eqref{eq:linear-entropy} realizes $\bh$ in bits, and the
\replemma{} proves Shannon-tightness. Clearing denominators gives
the assertion for rational-valued polymatroids.
\end{proof}

\subsection{Cycles}
\label{sec:cycle-proof}

Let $C_n$ be the cycle on $V=\{1,\ldots,n\}$ with edges
$\{i,i+1\}$, where indices are read modulo $n$ and $n\geq3$.

\begin{theorem}[Cycles]\label{thm:cycle-main}
The cycle $C_n$ is Shannon-tight. Every integer-valued polymatroid
in $\FC$ is linearly representable over $\RR$ and over some finite
field. Every rational-valued polymatroid in $\FC$ has a positive
integer multiple with these properties.
\end{theorem}

\subsubsection{Representation by connected vertex sets}
\label{cy:sec:structure}

Let $\Ical$ consist of the nonempty vertex sets $I$ for which
$C_n[I]$ is connected. These are $V$ and all nonempty proper circular
intervals, including singletons. Recall that $\urank_I(A)$ equals one
if $I$ meets $A$ and zero otherwise.

\begin{proposition}\label{cy:thm:representation}
A normalized set function $\bh$ belongs to $\FC$ if and only if it
has a representation
\begin{equation}
  \bh=\sum_{I\in\Ical}b_I\urank_I
  \label{cy:eq:standard}
\end{equation}
with real coefficients satisfying
\begin{equation}
  b_I\geq0\quad(I\in\Ical\setminus\{V\}),\qquad
  b_V+\sum_{\substack{I\in\Ical\setminus\{V\}\\ i,j\in I}}b_I
           \geq0\quad(i,j\in V,\ i\ne j).
  \label{cy:eq:parameters}
\end{equation}
The coefficients are unique and are integers whenever $\bh$ is
integer-valued.
\end{proposition}

The distinction between a path and a cycle lies in a single
coefficient. On a path all interval coefficients are nonnegative.
On a cycle only $b_V$ can be negative. In that case, passing from the
sum over proper intervals to $\bh$ subtracts the same amount from
the rank of every nonempty set. This is exactly the operation we will
realize by geometric Dilworth truncation.

For a normalized function $\bh$, put
$\bh^{\rm co}(X)=\bh(V)-\bh(V\setminus X)$. Define
\begin{equation}
 b_X=\sum_{Y\subseteq X}(-1)^{|X|-|Y|}\bh^{\rm co}(Y)
        \qquad(X\subseteq V).
 \label{cy:eq:mobius}
\end{equation}
Then $b_\varnothing=0$, and M\"obius inversion gives
$\bh^{\rm co}(X)=\sum_{Y\subseteq X}b_Y$. Consequently,
\begin{equation}
 \bh(A)=\bh^{\rm co}(V)-\bh^{\rm co}(V\setminus A)
       =\sum_{\substack{X\subseteq V\\X\cap A\ne\varnothing}}b_X
       =\sum_{\varnothing\ne X\subseteq V} b_X\urank_X(A).
 \label{cy:eq:all-subsets}
\end{equation}
This is the signed $I$-measure expansion~\cite[Theorem~3.6]{Yeung2008}.
The inversion proves uniqueness and integrality. It remains to
determine which of these coefficients can occur on $\FC$.

\begin{lemma}\label{cy:lem:disconnected}
If $\bh\in\FC$ and $C_n[X]$ is disconnected, then $b_X=0$.
\end{lemma}

\begin{proof}
Let $X_1,\ldots,X_m$ be the vertex sets of the components of
$C_n[X]$, where $m\geq2$. Put $S=V\setminus X$ and $\bg=\bh/S$.
For $Y\subseteq X$, Lemma~\ref{lem:cutset} yields
\begin{equation}
 \begin{aligned}
  \bh^{\rm co}(Y)
    &=\bg(X)-\bg(X\setminus Y)\\
    &=\sum_{s=1}^m\bigl(\bg(X_s)-\bg(X_s\setminus Y)\bigr)
     =\sum_{s=1}^m\bh^{\rm co}(Y\cap X_s).
 \end{aligned}
 \label{cy:eq:cutset-additivity}
\end{equation}
In~\eqref{cy:eq:mobius}, the contribution of the $s$th summand
vanishes. Indeed, choose any $x\in X\setminus X_s$ and pair each
$Y\subseteq X$ omitting $x$ with $Y\cup\{x\}$. The two values agree
and their signs are opposite. Thus $b_X=0$.
\end{proof}

This proof of the vanishing of disconnected $I$-measure atoms
\cite[Theorem~12.25]{Yeung2008} applies to every graph.
The next step uses the geometry of a cycle.

\begin{lemma}\label{cy:lem:nonnegative}
If $\bh\in\FC$, then $b_I\geq0$ for every proper interval
$I\in\Ical\setminus\{V\}$.
\end{lemma}

\begin{proof}
For a singleton, $b_{\{i\}}=\bh(V)-\bh(V\setminus\{i\})\geq0$.
For $2\leq |I|\leq n-1$, let $i,j$ be the endpoints of the induced
path $C_n[I]$ and put $S=V\setminus I$. By~\eqref{cy:eq:all-subsets},
\begin{equation}
  I_{\bh}(i;j\mid S)=\sum_{\{i,j\}\subseteq Y\subseteq I} b_Y=b_I.
  \label{cy:eq:weightCI}
\end{equation}
Every proper subset of $I$ containing both endpoints induces a
disconnected subgraph, so the last equality follows from
Lemma~\ref{cy:lem:disconnected}. Nonnegativity of conditional mutual
information proves the claim.
\end{proof}

The endpoint argument does not apply to the full cycle. Both signs of
$b_V$ occur. The function $\urank_V$ has $b_V=1$, whereas the rank
function of $U_{2,3}$ on a triangle has $b_V=-1$ and $b_I=1$ on each
two-element set, with all other coefficients zero.

\begin{lemma}\label{cy:lem:parameters}
Let $\bh$ be given by~\eqref{cy:eq:standard}, with $b_I\geq0$ for
every $I\ne V$. Then $\bh\in\FC$ if and only if
\begin{equation}
 b_V\geq-\min_{\substack{i,j\in V\\i\ne j}}
             \sum_{\substack{I\in\Ical\setminus\{V\}\\i,j\in I}}b_I.
 \label{cy:eq:full-coefficient}
\end{equation}
\end{lemma}

\begin{proof}
For disjoint $A,B,S$, a direct calculation gives
\begin{equation}
 I_{\urank_I}(A;B\mid S)
   =\one_{\{I\cap A\ne\varnothing,\ I\cap B\ne\varnothing,\
             I\cap S=\varnothing\}}.
 \label{cy:eq:atom-CI}
\end{equation}
Thus the second family of inequalities in~\eqref{cy:eq:parameters}
is precisely $I_{\bh}(i;j)\geq0$ for distinct $i,j$. This proves
necessity of~\eqref{cy:eq:full-coefficient}.

Conversely, assume~\eqref{cy:eq:full-coefficient}. The function $\bh$
is normalized, and its elemental expressions are
\begin{align}
  \bh(V)-\bh(V\setminus\{i\})&=b_{\{i\}},\label{cy:eq:elementalH}\\
  I_{\bh}(i;j\mid K)&=
     \sum_{\substack{I\in\Ical\\i,j\in I,\ I\cap K=\varnothing}} b_I.
     \label{cy:eq:elementalI}
\end{align}
If $K\ne\varnothing$, only proper intervals contribute to the sum.
If $K=\varnothing$, nonnegativity is exactly the assumed bound.
Hence $\bh$ is a polymatroid. Whenever $S$ separates $A$ from $B$,
no connected set can meet both while avoiding $S$. The right-hand
side of~\eqref{cy:eq:atom-CI} therefore vanishes for every $I\in\Ical$,
including $V$. By linearity, $\bh$ satisfies~\eqref{eq:FG}.
\end{proof}

\begin{proof}[Proof of Proposition~\ref{cy:thm:representation}]
The unique expansion~\eqref{cy:eq:all-subsets} reduces
to~\eqref{cy:eq:standard} by Lemma~\ref{cy:lem:disconnected}.
Lemmas~\ref{cy:lem:nonnegative} and~\ref{cy:lem:parameters} give
exactly the necessary and sufficient conditions~\eqref{cy:eq:parameters}.
\end{proof}

\subsubsection{Linear representations and Dilworth truncation}
\label{cy:sec:almost-entropic}

Let $\bh'$ be an integer-valued polymatroid and let $k\geq0$ be an
integer such that $\bh'(i)\geq k$ for every $i\in V$. The Dilworth
truncation of $\bh'-k$ vanishes at $\varnothing$ and takes the value
\begin{equation}
  \min_{\mathcal P\in\Pi(A)}\;
     \sum_{B\in\mathcal P}\bigl(\bh'(B)-k\bigr)
  \label{cy:eq:dilworth}
\end{equation}
on each nonempty $A\subseteq V$, where $\Pi(A)$ is the set of
partitions of $A$ into nonempty blocks
\cite[Definition~2.6]{AntoliniDewarTanigawa}. By Lov\'asz's geometric
Dilworth truncation theorem, a real linear representation of $\bh'$
yields one for this truncation
\cite[Theorem~2.10]{AntoliniDewarTanigawa}. The hyperplane case
$k=1$ is also given in~\cite[Theorem~2.2]{Tanigawa2012}.

\begin{lemma}\label{cy:lem:rank-reduction}
Suppose $\bh'$ is linearly representable over $\RR$ and $k$ is a
nonnegative integer. If $\bh=\bh'-k\urank_V$ is a polymatroid,
then $\bh$ is linearly representable over $\RR$.
\end{lemma}

\begin{proof}
Since $\bh'(i)=\bh(i)+k\geq k$, the geometric truncation theorem
applies. For every nonempty $A$ and every $\mathcal P\in\Pi(A)$,
subadditivity of $\bh$ gives
\begin{equation}
 \sum_{B\in\mathcal P}\bigl(\bh'(B)-k\bigr)
      =\sum_{B\in\mathcal P}\bh(B)\geq\bh(A).
 \label{cy:eq:partition-bound}
\end{equation}
The one-block partition attains equality. Thus~\eqref{cy:eq:dilworth}
equals $\bh(A)$, and both functions vanish at the empty set.
\end{proof}

\begin{lemma}[Passage to a finite field]\label{lem:finite-field-transfer}
Every polymatroid linearly representable over $\CC$ is linearly
representable over a finite field.
\end{lemma}

\begin{proof}
Concatenate bases of the representing subspaces into a single complex
matrix. Its column matroid is representable over a finite field
\cite[Corollary~6.8.13]{Oxley}. In a representation of that matroid,
the ranks of all subsets of columns are preserved. In particular,
taking the spans of the original blocks of columns preserves every
rank of the polymatroid.
\end{proof}

\begin{proof}[Proof of Theorem~\ref{thm:cycle-main}]
Let $\bh\in\FC$ be integer-valued. By
Proposition~\ref{cy:thm:representation}, the function
\begin{equation}
  \bh'=\sum_{I\in\Ical\setminus\{V\}} b_I\urank_I
  \label{cy:eq:positive-part}
\end{equation}
is a nonnegative integer combination of rank-one functions and hence
has a real linear representation. If $b_V\geq0$, the same argument
applies to $\bh=\bh'+b_V\urank_V$. If $b_V<0$, apply
Lemma~\ref{cy:lem:rank-reduction} with $k=-b_V$.

Extending scalars from $\RR$ to $\CC$ preserves all ranks.
Lemma~\ref{lem:finite-field-transfer} gives the required finite-field
representation. Clearing denominators proves the rational-valued
assertion, and the \replemma{} proves Shannon-tightness.
\end{proof}

\begin{example}[A four-cycle]\label{cy:ex:four-cycle}
On $C_4$, set $b_{V\setminus\{s\}}=1$ for each $s\in V$, $b_V=-2$,
and all other coefficients equal to zero. Every pair of vertices lies
in two of the four three-vertex intervals, so~\eqref{cy:eq:parameters}
holds. The function $\bh'$ in~\eqref{cy:eq:positive-part} has rank
three on singletons and four on sets of size at least two. Consequently,
\[
  \bh(A)=\bh'(A)-2\urank_V(A)=\min\{|A|,2\}.
\]
This is the rank function of $U_{2,4}$. The columns of the matrix
\[
  \begin{pmatrix}
   1&0&1&1\\
   0&1&1&-1
  \end{pmatrix}
  \quad\text{over }\FF_3
\]
give an explicit representation. Each column is nonzero, and every
pair is independent.
\end{example}

\begin{example}[A five-cycle]\label{cy:ex:five-cycle}
On $C_5$, let $I_s=\{s,s+1,s+2\}$ for $s\in V$. Set $b_{I_s}=1$
for all $s$, $b_V=-1$, and all other coefficients equal to zero.
Thus
\begin{equation}
 \bh'=\sum_{s=1}^5\urank_{I_s},\qquad
 \bh=\bh'-\urank_V.
 \label{cy:eq:C5-example}
\end{equation}
Every pair lies in at least one $I_s$, so~\eqref{cy:eq:parameters}
gives $\bh\in F_{C_5}$. Counting the intervals that meet $A$ gives
\[
  \bh(A)=
  \begin{cases}
   0,& A=\varnothing,\\
   2,& |A|=1,\\
   3,& A\text{ consists of two adjacent vertices},\\
   4,& A\text{ consists of two nonadjacent vertices or }|A|\geq3.
  \end{cases}
\]
Here $\bh'(V)=5$ and $\bh(V)=4$. Lemma~\ref{cy:lem:rank-reduction}
identifies $\bh$ with the Dilworth truncation of $\bh'-1$.
\end{example}

\subsection{Triangles with attached paths}
\label{sec:triangle-proof}

A $\Delta$--$Y$ transformation replaces the three edges of a triangle
by three edges joining its vertices to a new vertex
\cite[pp.~43--44]{uc:Bollobas1998}. Eliminating the new vertex reverses
the transformation. The extension used for vertex elimination therefore
allows us to pass from a triangle to a three-branch tree.

\begin{lemma}\label{uc:lem:joint-vertex}
Let $C$ be the vertex set of a triangle in a graph $G$ on $V$.
Let $\widehat G$ be obtained by a $\Delta$--$Y$ transformation at $C$,
with new vertex $v_0$. For $\bh\in F_G$, define
\[
  \widehat{\bh}(A)=\bh(A),\qquad
  \widehat{\bh}(Av_0)=\bh(A\cup C)\qquad(A\subseteq V).
\]
Then $\widehat{\bh}\in F_{\widehat G}$ and $\widehat{\bh}|_V=\bh$.
The extension preserves integer and rational values.
\end{lemma}

\begin{proof}
We have $N_{\widehat G}(v_0)=C$ and
$\operatorname{Elim}_{v_0}(\widehat G)=G$. The formula is precisely
the extension~\eqref{eq:elimination-extension} in the proof of
Theorem~\ref{uc:lem:minor-lift}.
\end{proof}

\begin{theorem}[Triangles with attached paths]\label{uc:thm:triangle-paths}
Let $G=\Delta(\ell_1,\ell_2,\ell_3)$ with $\ell_i\geq0$, including
$G=C_3$ when all three lengths are zero. The graph $G$ is Shannon-tight.
Every integer-valued $\bh\in F_G$ is linearly representable over every
field and is entropic in bits. Every rational-valued $\bh\in F_G$ has
a positive integer multiple with these properties.
\end{theorem}

\begin{proof}
The $\Delta$--$Y$ transformation gives
$T=S(\ell_1+1,\ell_2+1,\ell_3+1)$, with each branch beginning at
the new root $v_0$ and passing through a triangle vertex.
The tree is Shannon-tight by Theorem~\ref{thm:tree-main}, and so is
$G$ by Theorem~\ref{uc:lem:minor-lift}.

Fix a field $\mathbb K$ and an integer-valued $\bh\in F_G$. By
Lemma~\ref{uc:lem:joint-vertex}, the extension $\widehat{\bh}$ belongs
to $F_T$ and is integer-valued. The new root has rank $\bh(C)$, which
may be smaller than $\bh(V)$. The root decomposition in
Proposition~\ref{tr:thm:root-decomposition} covers this case as well.
By Theorem~\ref{thm:tree-main}, $\widehat{\bh}$ has a representation
over $\mathbb K$. Deleting the subspace assigned to $v_0$ gives a
representation of $\bh$ over the same field. Taking $\mathbb K=\FF_2$
in~\eqref{eq:linear-entropy} gives the entropy assertion. Clearing
denominators proves the last claim.
\end{proof}

\section{Exact entropicity of integer-valued polymatroids}
\label{sec:exact}

Example~\ref{cy:ex:four-cycle} and~\eqref{eq:linear-entropy} give
$(\log_2 3)\br_{U_{2,4}}\in\Gamma_4^*$. The factor $\log_2 3$ cannot
simply be dropped. This follows from the characterization of the
entropic multiples of $\br_{U_{2,4}}$ by Chen, Cheng, and
Bai~\cite[Proposition~2]{ChenChengBai2021}. We give a short proof
for the case needed here.

\begin{lemma}\label{lem:binary-obstruction}
The rank function of $U_{2,4}$ is not entropic in bits.
\end{lemma}

\begin{proof}
Suppose $X_1,X_2,X_3,X_4$ have joint entropies
$H(X_A)=\min\{|A|,2\}$ for all $A\subseteq\{1,2,3,4\}$. Every two
variables are independent, and every pair determines the full tuple
since $H(X_i,X_j)=H(X_1,X_2,X_3,X_4)=2$ for $i\ne j$. Let $p$ be the
joint mass function and $p_i$ the marginal of $X_i$. At every support
point $x$ we therefore have
\begin{equation}
 p(x)=\Pr\{X_i=x_i,X_j=x_j\}=p_i(x_i)p_j(x_j)
       \qquad(i\ne j).
 \label{eq:pair-product}
\end{equation}

Comparing pairs with a common index in~\eqref{eq:pair-product} shows
that the four positive numbers $p_i(x_i)$ are equal at each $x$.
Fix a symbol $a$ with $p_1(a)>0$. Pairwise independence ensures that
every supported symbol of $X_2,X_3,X_4$ occurs with $a$, so each has
probability $p_1(a)$. Fixing a symbol of $X_2$ gives the same conclusion
for all supported symbols of $X_1$. Since $H(X_i)=1$, each $X_i$ is
uniform on two symbols. The four values of $(X_1,X_2)$ therefore
determine exactly four joint support points.

For each $i$, choose a symbol $a_i$ of $X_i$ and put
$Z_i=\one_{\{X_i=a_i\}}-\tfrac12$. Then
$\mathbb E[Z_i^2]=1/4$ and $\mathbb E[Z_i Z_j]=0$ for $i\ne j$.
This gives four nonzero pairwise orthogonal vectors in the
three-dimensional real space of mean-zero functions on the joint
support, a contradiction.
\end{proof}

\Needspace{11\baselineskip}
\begin{proof}[Proof of Theorem~\ref{thm:exact}]
\emph{\ref{exact:all}$\Rightarrow$\ref{exact:binary}$\Rightarrow$\ref{exact:entropy}.}
Choose the field $\FF_2$. Equation~\eqref{eq:linear-entropy} gives
$H(X_A)=\bh(A)$ for all $A\subseteq V$. Since $\bh\in F_G$, the
resulting random vector is an MRF represented by $G$.

\smallskip
\noindent\emph{\ref{exact:entropy}$\Rightarrow$\ref{exact:minors}.}
Assume that every integer-valued $\bh\in F_G$ is entropic in bits.
This property passes to every generalized minor $H$ of $G$.
Indeed, Theorem~\ref{uc:lem:minor-lift} extends any integer-valued
polymatroid in $F_H$ to an integer-valued one in $F_G$. Restricting
the corresponding random vector recovers the original entropy function
with the same unit.

If $G$ had an ordinary $K_{1,4}$ minor, then
\eqref{eq:star-square-reductions} would give a generalized diamond
minor. This contradicts Proposition~\ref{prop:obstructions}, whose
integer-valued polymatroid $\bnu$ is not even almost entropic.
An ordinary $C_4$ minor is likewise impossible by
Example~\ref{cy:ex:four-cycle} and Lemma~\ref{lem:binary-obstruction}.

\smallskip
\noindent\emph{\ref{exact:minors}$\Rightarrow$\ref{exact:all}.}
Suppose $G$ has neither $C_4$ nor $K_{1,4}$ as an ordinary minor.
Both $D$ and $C_4^+$ contain a four-cycle, so $G$ excludes all three
ordinary minors in Theorem~\ref{thm:classification}\ref{class:ordinary}.
Furthermore, every cycle of length at least four contracts to $C_4$.
The component description in Theorem~\ref{thm:classification}\ref{class:components}
therefore leaves only trees with at most three leaves and triangles
with at most one path attached at each vertex, including the triangle
itself.

Fix any field $\mathbb K$ and any integer-valued $\bh\in F_G$.
By Theorems~\ref{thm:tree-main} and~\ref{uc:thm:triangle-paths}, the
restriction of $\bh$ to each component has a linear representation
over $\mathbb K$. Their direct sum represents $\bh$ over $\mathbb K$
by~\eqref{eq:components}.
\end{proof}

\begin{example}[An obstruction on every cycle of length at least four]
\label{ex:cycle-family}
For $n\geq4$, partition $V(C_n)$ into four nonempty intervals
$P_1,\ldots,P_4$ in cyclic order. Contracting each interval to a vertex
gives $C_4$. Lifting $\br_{U_{2,4}}$ by~\eqref{uc:eq:minor-lift}
gives the integer-valued polymatroid
\[
 \bh(A)=\min\bigl\{2,\,|\{i:A\cap P_i\ne\varnothing\}|\bigr\}
 \qquad(A\subseteq V(C_n)).
\]
Thus $\bh\in F_{C_n}$. Assigning column $i$ of the matrix in
Example~\ref{cy:ex:four-cycle} to every vertex of $P_i$ represents
$\bh$ over $\FF_3$. Its restriction to one vertex from each interval
is $\br_{U_{2,4}}$, so $\bh$ is not entropic in bits.
\end{example}

\section*{AI disclosure}
Without AI assistance, the authors conceived the central idea of this
paper, developed the forbidden-minor approach, and conducted the initial
research. They used ChatGPT (OpenAI) throughout the remainder of the
research and the preparation of the manuscript. This assistance included
formulating results, developing proofs, checking calculations, and
revising the exposition. The authors take full responsibility for the
content of this paper.

\end{document}